\documentclass[12pt,reqno]{amsart}
\usepackage[margin=2.5cm]{geometry}
\usepackage[utf8]{inputenc}
\usepackage[foot]{amsaddr}
\usepackage[superscript,biblabel]{cite}
\title[A Mathematical Treatment of Idea Prioritisation Methods]{A Mathematical Treatment of\\ Idea Prioritisation Methods}
\author{Wang Pok Lo}
\address{School of Medicine and Biomedical Sciences, Green Templeton College, University of Oxford, Oxford, UK}
\email{pok.lo@gtc.ox.ac.uk}
\date{Revised 9 December 2026}
\usepackage{graphicx,booktabs}
\usepackage{bbm}
\usepackage{amsthm}
\usepackage{amsmath}
\usepackage{amssymb}
\usepackage{cases}
\usepackage{microtype}
\usepackage{hyperref}

\newtheorem{result}{PAS}
\newcounter{subresult}

\renewcommand{\thesubresult}{\theresult\alph{subresult}}

\newenvironment{subresults}
  {%
    \refstepcounter{result}%
    \setcounter{subresult}{0}%
  }
  {}

\newenvironment{subresult}
  {%
    \refstepcounter{subresult}%
    \par\noindent
    \textbf{PAS \thesubresult.}\ \itshape
  }
  {\par}

\newtheorem{lemma}{Lemma}
\newtheorem{procedure}{Procedure}
\newtheorem{corollary}[lemma]{Corollary}
\theoremstyle{definition}
\newtheorem{definition}{Definition}[section]
\theoremstyle{remark}

\numberwithin{equation}{section}
\DeclareRobustCommand{\SkipTocEntry}[5]{}
\begin{document}
\begin{abstract}
    \phantom{}

    \noindent
    \textbf{Background:} In recent decades, many methodologies have been proposed to help stakeholder groups decide on the best ideas to implement in order to meet a prespecified objective. Some of these methodologies have found substantial uptake in domains including health policy, political science, climate science and management science. With the birth of ideometrics in 2025 -- an emerging science studying the generation, evaluation and prioritisation of ideas, it would be fitting to develop a formal quantitative classification and description of idea prioritisation methods. 

    \noindent
    \textbf{Methods:} Notation was developed in order to broadly classify methods under idea-criteria evaluability, from which the more specific concept of a prioritisation attainment sequence (PAS) was introduced. The PAS captures (i) how criteria used for idea evaluation are weighted, (ii) how ideas are scored and aggregated across participants, and (iii) how the criterion weights and aggregated idea scores can be combined to form a vector of ideas indexed by priority. The terms ``aggregate criterion rating for evaluation'' and ``aggregate idea rating'' were introduced to describe the mathematical functions representing (i) and (ii) respectively.
    
    \noindent
    \textbf{Results:} The idea-criteria evaluability and the PAS of each of the following commonly used methods were computed for illustration: multi-voting; nominal group technique; Delphi process; RAND/UCLA appropriateness method; Thurstone's paired comparison method; group analytic hierarchical process, and the Child Health and Nutrition Research Initiative method. These computations demonstrated that the PAS could handle large variations in scoring options, aggregation techniques and feedback-dependent mechanisms across single-criteria and multi-criteria methods.
    
    \noindent
    \textbf{Conclusions:} The mathematical framework developed in this paper may provide a standardised approach towards understanding how ideas are currently generated, evaluated and prioritised as part of group decision-making. In addition, the PAS can help identify areas of methodological similarities, and can provide a foundation for the design of ideometrics studies.
\end{abstract}
\maketitle
\newpage
\section{Introduction}\label{intro}
Ideometrics is a new scientific discipline proposed by Rudan and Sheikh\cite{rudan2025ideometrics} that studies the processes of idea generation, evaluation and prioritisation. In recent decades, numerous methodologies\cite{dalkey1963experimental,belton2012multiple,saaty1987analytic,rudan2008setting,van1971nominal,brook1986method} have been proposed to help stakeholder groups decide on the best ideas to implement in order to meet a prespecified objective. These methodologies have found substantial importance in many domains including health policy\cite{sheikh2019agreeing, hahn1999kentucky}, political science\cite{saaty1977theory,wagner2016future}, climate science\cite{de2009adapting,qin2008mcdm} and management science\cite{luthra2017integrated}. 

The abundance of decision analysis and priority setting methods has led to the development of their broad classifications, allowing better understanding of what parameters and conditions each method requires, and serving as tools for method selection. Examples include
comprehensive qualitative taxonomies of multi-criteria decision-analysis (MCDA) methods\cite{kabak2017multiple,cinelli2020support,cinelli2022recommending,boix2023systematic,huang2026meta}, and quantitative characterisations of methods that use pairwise comparison matrices\cite{xia2015consistency}.
However, these are specific instances of the more general case of group decision-making; for instance, some consensus-based methods such as the Delphi process\cite{okoli2004delphi} and the nominal group technique (NGT)\cite{mcmillan2016use} lie outside the MCDA framework, and use individual (rather than pairwise) idea evaluation methods. Note that comparisons between Delphi, NGT and MCDA have been studied\cite{mukherjee2018comparison}, but only qualitative descriptions were provided. 

To the best of the author's knowledge, a quantitative classification of all group decision-making methods for idea evaluation and prioritisation does not seem to have been developed. This paper will provide such a classification that will be used to construct a mathematical formulation of the idea prioritisation process, which may assist in the algorithmic understanding of the steps intrinsic to each method, and may provide a foundation for the development of new methods. As this paper is intended to serve as a technical document, discussions of the wider multi-disciplinary consequences of ideometrics or their philosophical and historical accounts will be kept to a minimum; such discussions may be found in Rudan and Sheikh\cite{rudan2025ideometrics}, and Rudan and Kerr \cite{rudan2026towards}. Here, a quantitative exposition of idea prioritisation methods will be undertaken using a two-step approach: 
\begin{itemize}
    \item idea-criteria evaluability (Section \ref{ice}): the constraints under which each idea is evaluated;
    \item prioritisation attainment sequence (Section \ref{pas}): the mathematical way in which criteria are weighted, how each idea is evaluated against each criterion based on the above constraints, and how criterion weights can be combined with idea evaluation to create a list of ideas ordered by priority.
\end{itemize}

In Section \ref{examples}, both of these concepts will be illustrated for each of the following commonly used methods: multi-voting; nominal group technique; Delphi process; RAND/UCLA appropriateness method; Thurstone's paired comparison method; group analytic hierarchical process, and the Child Health and Nutrition Research Initiative method. The paper will conclude by discussing potential extensions to both concepts, and more generally, how this quantitative interpretation of ideometrics can facilitate further development of this scientific discipline.

\section{Idea-Criteria Evaluability}\label{ice}

Idea prioritisation is a product of idea evaluation. Idea evaluation requires at minimum the following three parameters: participants, ideas, and criteria; an idea must be evaluated against one or more criteria by one or more participants (whether by humans or by artificial intelligence models). Table \ref{notationideatable} provides the corresponding notation, so that $U=\{U_1,\cdots,U_n\}$, $I=\{I_1,\cdots,I_N\}$ and $C=\{C_1,\cdots,C_M\}$ denote the sets of participants, ideas and criteria respectively.

\begin{table}[htbp]
    \centering
    \begin{tabular}{cl}\toprule
       Notation & Meaning\\\midrule
       $n$ & Number of participants \\
       $U_i$  & Participant $i$ ($i=1,\cdots,n$) \\
       $N$ & Number of ideas \\
       $I_r$ & Idea $r$ ($r=1,\cdots,N$) \\
       $M$ & Number of criteria to evaluate each idea \\
       $C_j$ & Criterion $j$ ($j=1,\cdots,M$) \\
       $w_j$ & Weight of criterion $j$ \\
       $S_{rji}$ & Score of idea $r$ against criterion $j$ by participant $i$\\
       $\#$& Number of occurrences\\\bottomrule
    \end{tabular}
    \caption{Notation adopted for idea evaluation}
    \label{notationideatable}
\end{table}

In this paper, the theme of group decision-making is assumed, so $n>1$. At the individual participant level, idea evaluation depends on two components:
\begin{enumerate}
    \item The number of ideas involved in each individual evaluative judgement by each participant, henceforth termed the \textit{evaluation cardinality} of an idea, and denoted by $e_I$:
    \begin{itemize}
        \item $e_I=1$ if each idea is evaluated independently of other ideas;
        \item $e_I=2$ if each idea is evaluated against another idea (pairwise comparison), and
        \item $e_I=N$ if all ideas must be assessed (directly or indirectly) in order to evaluate each idea; for example, assigning a unique integer score between $1$ and $N$ inclusive to each idea requires direct assessment of all ideas (see Section \ref{ngt}), whereas selecting a preferred subset of ideas still requires assessment of all ideas to make an informed selection, but some unselected ideas may not have been directly assessed (e.g. if the maximum subset size has been reached; see Section \ref{multivoting}).
    \end{itemize}
    \item The number of criteria that each idea is evaluated against, denoted by $|C|$:
    \begin{itemize}
        \item $|C|=1$ if there is only one criterion, and
        \item $|C|=M$ if there are $M>1$ criteria. In this case, the criteria are often weighted in order to arrive at a single metric used for idea prioritisation. The procedure of criterion weighting will therefore depend on the evaluation cardinality of a criterion (henceforth denoted by $e_C$), which can be $1$, $2$ or $M$, analogous to the evaluation cardinality of an idea:
        \begin{itemize}
            \item $e_C=1$ if each criterion is weighted independently of other criteria;
            \item $e_C=2$ if each criterion is weighted relative to another criterion, and
            \item $e_C=M$ if all criteria must be assessed in order to assign a weight to each criterion.
        \end{itemize}
    \end{itemize}
\end{enumerate}

To summarise this classification, the concept of \textit{idea-criteria evaluability} is now proposed.

\begin{definition}\label{icedef}
    Idea-criteria evaluability of an idea prioritisation method is an attribute that captures the evaluation cardinalities and number of criteria permitted by the method. Notationally, every idea prioritisation method is $e_I/|C|/e_C$-evaluable. Where there is only one criterion, the notation may be shortened to $e_I/1$-evaluability.
\end{definition} 

Based on the above combinations, there are 12 classes of idea-criteria evaluability as shown in Table \ref{icetable}. Theoretically, these classes are not exhaustive since the evaluation cardinality of an idea may not equal $1$, $2$ or $N$ (e.g. $e_I=3$). However, triplewise (or higher-order) comparisons appear to be extremely uncommon both in practice and in the literature, and will be outside the scope of this paper.

\begin{table}[htbp]
    \centering
    \begin{tabular}{|c|c|c|c|}\hline
       $1/1$-evaluable  & $1/M/1$-evaluable & $1/M/2$-evaluable & $1/M/M$-evaluable \\
       \small{(e.g. Section \ref{rand})} & & & \small{(e.g. Section \ref{chnri})} \\\hline
       $2/1$-evaluable  & $2/M/1$-evaluable & $2/M/2$-evaluable & $2/M/M$-evaluable \\
        \small{(e.g. Section \ref{pcm})} & & \small{(e.g. Section \ref{ahp})} & \\\hline
       $N/1$-evaluable & $N/M/1$-evaluable & $N/M/2$-evaluable & $N/M/M$-evaluable\\
        \small{(e.g. Section \ref{multivoting})} & & & \\\hline
    \end{tabular}
    \caption{Examples of idea-criteria evaluability. Note that this notation appears similar to Kendall's notation in queueing theory \cite{kendall1953stochastic}.}
    \label{icetable}
\end{table}
\newpage
\section{The Prioritisation Attainment Sequence}\label{pas}
The establishment of the idea-criteria evaluability of a prioritisation method will be a core component of mathematically formulating the entire idea prioritisation process.

\begin{procedure}[Idea prioritisation through group decision-making]\label{ideaprocedure} 
\end{procedure}
 \begin{enumerate}
    \item \textbf{Idea generation} produces a set of raw ideas. \textit{(Optional: these ideas may undergo refinement prior to evaluation)}
    \item \textbf{Idea evaluation} requires participants to score the ideas against each criterion, according to the evaluation cardinality of an idea. The aggregate-level score across all participants is subsequently computed for prioritisation, which may be weighted by all relevant criteria. Criterion weighting is usually conducted prior to idea evaluation, but in this paper, this process is captured within idea evaluation with the aim of developing a unified, idea-centric framework. \textit{(Optional: criteria may be weighted by a group separate to the participants who evaluate the ideas)}
    \item \textbf{Idea prioritisation} ranks each idea by its aggregate-level score. \textit{(Optional: the entire process of idea generation, evaluation and prioritisation may be repeated ad libitum based on the current list of ranked ideas)}
\end{enumerate} Procedure \ref{ideaprocedure} describes the process of prioritisation of (evaluated ideas that (were generated)). This composition may be represented functionally as $$\text{idea generation function; evaluation function; prioritisation function}$$ where for two functions $f$ and $g$, the semicolon operator (reverse composition) is such that $f;g$ denotes the composition $g\circ f$. When the idea generation function output a set of ideas, the composition may also be written as $$\text{set of ideas }\triangleleft\text{ evaluation function; prioritisation function}$$ where the left-triangle operator (reverse application) is such that $x\triangleleft f$ denotes $f(x)$ when $x$ is an argument. The concept of a \textit{prioritisation attainment sequence} (PAS) can now be proposed.

\begin{definition}\label{pasdef} The prioritisation attainment sequence (PAS) of an idea prioritisation method is a composite function with structure \begin{align}\label{pasdefeqn}
\left\langle\begin{matrix}G_I;\mathrm{AIR}_{e_I}\\G_C;\mathrm{ACRE}_{e_C}\end{matrix}\right\rangle;F_{I,C};R\quad\text{which yields}\quad\left\langle\begin{matrix}I\triangleleft\mathrm{AIR}_{e_I} \\C\triangleleft\mathrm{ACRE}_{e_C}\end{matrix}\right\rangle;F_{I,C};R
\end{align} where $G_I$ is an idea generation function; $G_C$ is a criterion generation function; $I$ is the set of ideas; $C$ is the set of criteria; $e_I$ and $e_C$ are the evaluation cardinalities of an idea and a criterion respectively; AIR is the aggregate idea rating (Section \ref{air}); ACRE is the aggregate criterion rating for evaluation (Section \ref{acre}); $F_{I,C}$ is a function weighting idea scores according to criterion weights; and $R$ is a ranking operator for idea prioritisation.
\end{definition}

The first term in (\ref{pasdefeqn}) corresponds to step (1) of Procedure \ref{ideaprocedure}. The second term in (\ref{pasdefeqn}) is essentially an elaboration of $e_I/|C|/e_C$-evaluability, where the colon indicates the scoring procedure that follows it. The second and third terms in (\ref{pasdefeqn}) correspond to step (2) of Procedure \ref{ideaprocedure}. The final term in (\ref{pasdefeqn}) corresponds to step (3) of Procedure \ref{ideaprocedure}.

In this paper, the prioritisation attainment sequences discussed will take the structure of $$\text{either}\quad\left\langle\begin{matrix}G_I;\mathrm{AIR}_{e_I}\\C\triangleleft\mathrm{ACRE}_{e_C}\end{matrix}\right\rangle;F_{I,C};R\quad\text{or}\quad\left\langle\begin{matrix}I\triangleleft\mathrm{AIR}_{e_I}\\C\triangleleft\mathrm{ACRE}_{e_C}\end{matrix}\right\rangle;F_{I,C};R$$ since the primary focus is on the processes of idea generation, evaluation and prioritisation, rather than the process of criterion generation. 

As a simple illustration of the PAS, if $|C|=1$ then $\mathrm{ACRE}=F_{I,C}=\operatorname{Id}$ (identity function) since there would be no weighting of criteria, so the PAS may be written as $\left\langle\begin{matrix}G_I;\mathrm{AIR}_{e_I}\\\mathrm{Id}\end{matrix}\right\rangle;\mathrm{Id};R$. Furthermore, if each idea generated from $G_I$ were individually scored either $0$ (bad) or $1$ (good) by each participant, and the participant scores were summed for each idea, the PAS may be written as $\left\langle\begin{matrix}G_I;(\mathbbm1;\Sigma;\mathrm{Id})_1\\\mathrm{Id}\end{matrix}\right\rangle;\mathrm{Id};R$. The notation $(\mathbbm1;\Sigma;\mathrm{Id})$ will be explained in further detail in Section \ref{npair}.

\subsection{Compositional Representation of the Prioritisation Attainment Sequence}\label{comppas}

It may initially be helpful to convert Definition \ref{pasdef} to a more conventional compositional expression so that the PAS may be better algorithmically understood. The PAS may be described as $R(F_{I,C}(\textrm{AIR}(I),\textrm{ACRE}(C)))$ or equivalently, $$R\circ F_{I,C}\circ\langle\mathrm{AIR}\circ G_I,\mathrm{ACRE}\circ G_C\rangle$$ where the angle brackets indicate that $F_{I,C}$ is a bivariate function. An example of $F_{I,C}$ would be $\mu_{I,C}$, the weighted average of post-aggregated transformed scores for each idea; in this case, idea $r$ would have rating $\sum_jw_jF_I(A_I(S_{rji}))/\sum_jw_j$ using the notation in Table \ref{notationideatable} and Table \ref{comppastable}, which provides the compositional representation of the PAS for each class of idea-criteria evaluability. The notation $F_\bullet$, $A_\bullet$ and $S_\bullet$ will be explained in Sections \ref{air} and \ref{acre}.


\begin{table}[htbp]
    \centering
    \begin{tabular}{p{3.2cm}p{12.8cm}}\toprule
       Evaluability  & Representation of PAS through Function Composition \\ \midrule
        $1/1$, $N/1$ & $R\circ F_I\circ A_I\circ S_I\circ G_I$ \\
        $1/M/1$, $1/M/M$ & $R\circ F_{I,C}\circ\langle F_I\circ A_I\circ S_I\circ G_I,F_C\circ A_C\circ S_C\circ G_C\rangle$ \\
        $N/M/1$, $N/M/M$ & $R\circ F_{I,C}\circ\langle F_I\circ A_I\circ S_I\circ G_I,F_C\circ A_C\circ S_C\circ G_C\rangle$ \\
        $2/1$& $R\circ F_I\circ A_I\circ F_{I\times I}\circ A_{I\times I}\circ S_{I\times I}\circ G_I$\\
        $2/M/1$, $2/M/M$ & $R\circ F_{I,C}\circ\langle F_I\circ A_I\circ F_{I\times I}\circ A_{I\times I}\circ S_{I\times I}\circ G_I,F_{A_C}\circ A_C\circ S_C\circ G_C\rangle$\\
        $1/M/2$, $N/M/2$ & $R\circ F_{I,C}\circ\langle F_I\circ A_I\circ S_I\circ G_I,F_C\circ A_C\circ F_{C\times C}\circ A_{C\times C}\circ S_{C\times C}\circ G_C\rangle$\\
        $2/M/2$ & $R\circ F_{I,C}\circ\langle F_I\circ A_I\circ F_{I\times I}\circ A_{I\times I}\circ S_{I\times I}\circ G_I,F_C\circ A_C\circ F_{C\times C}\circ A_{C\times C}\circ S_{C\times C}\circ G_C\rangle$
        \\\bottomrule
    \end{tabular}
    \caption{Representations of prioritisation attainment sequences as compositions of mathematical functions, according to idea-criteria evaluability. The generating functions $G_I$ and $G_C$ have been omitted from each representation for compactness. Notation is based on Sections \ref{air} and \ref{acre}.} 
    \label{comppastable}
\end{table}

\subsection{Aggregate Idea Rating (AIR)}\label{air}
The aggregate idea rating (AIR) is itself a composite function that mathematically describes how ideas are scored against each criterion, starting from the level of the individual participant. Examples are provided in Table \ref{exampletable} (discussed in further detail in Section \ref{examples}).
\subsubsection{Non-pairwise idea evaluation}\label{npair} When the evaluation cardinality of an idea is $1$ or $N$, the AIR takes the form $(S_I;A_I;F_I)$ where $$(S_I;A_I;F_I):=(\text{scoring function}; \text{aggregate function}; \text{post-aggregate transform}).$$ The scoring function $S_I$ converts each idea in $I$ to a vector of individual participant scores, with length equal to the number of participants who evaluated the idea. The participant codomain of $S_I$ is a numerical set that represents the scoring options available to each participant; for instance, if a participant were asked to rate the importance of an idea on a scale from 1 to 5, the participant codomain would be $\{1,2,3,4,5\}$. If a participant were asked whether an idea was feasible (binary choice), the participant codomain would be $\{0,1\}$, representing no and yes respectively.

The aggregate function $A_I$ then produces an aggregate-level metric (or a vector of metrics) based on the individual participant scores (in turn based on the scoring function) for each idea. This means that there will be $N$ aggregate-level values, one for each idea. Examples of an aggregate function include the mean and the median participant score. The aggregate function is the reason for considering the case $e_I=2$ separately in Section \ref{pair}, since aggregation is performed differently for pairwise comparisons.

Finally, the post-aggregate transform $F_I$ is a function that modifies the aggregate-level metric. For instance, consider the thresholding function that categorises an idea as inappropriate if the median participant score is at most $3$, appropriate if the median participant score is at least $7$, and inconclusive otherwise (further discussed in Section \ref{rand}). This function converts the aggregate-level metric (median participant score of each idea) to an ordinal metric (the appropriateness of each idea: appropriate, inappropriate or inconclusive).

Table \ref{notationairtable} provides the notation that will be used in this paper for various examples of $S_I$, $A_I$ and $F_I$. These examples will be referred to in Section \ref{examples} where the prioritisation attainment sequences for selected prioritisation methods will be computed.

\begin{table}[htbp]
    \centering
    \begin{tabular}{ccp{8cm}}\toprule
        Component &  Notation & Meaning\\\midrule
        Scoring function & $S_I$ & Non-specific scoring function\\
        & $\mathbbm1$ & Participant codomain of $S_I$ is $\{0,1\}$ \\
        & $[V]$ & Participant codomain of $S_I$ is $\{1,2,\cdots,V\}$ for integer $V>1$\\
        & $[V]_0$ & Participant codomain of $S_I$ is $\{0,1,2,\cdots,V\}$ \\
        Aggregate function & $A_I$ & Non-specific aggregate function \\
        & $\mu$ & Mean of participant scores for each idea \\
        & $\Sigma$ & Sum of (as above) \\
        & $m$ & Median of (as above) \\
        & GM & Geometric mean of (as above) \\
        & $\bf h$ & Frequency distribution of (as above) \\
        Post-aggregate transform & $F_I$ & Non-specific post-aggregate transform \\
        &$\rm Id$& Identity function \\
        &$T$& Thresholding function \\
        & $\Phi^{-1}$ & Inverse cumulative distribution function of \\ &&standard Gaussian \\
        & $\mathrm{Mat}^{\rm AHP}_N$ & AHP\cite{saaty1987analytic} pairwise comparison matrix of order $N$\\
        Pairwise scoring function & $S_{I\times I}$ & Non-specific pairwise scoring function \\
        & $\mathbbm1$ & Participant codomain of $S_{I\times I}$ is $\{0,1\}$ \\
        & $\mathbbm1;[V]$ & Participant codomain of $S_{I\times I}$ is $\{1,2,\cdots,V\}$ for ideas initially scored $1$\\
        Pairwise-aggregate function & $A_{I\times I}$ & Non-specific pairwise-aggregate function \\
        & $\mu$ & {\small Mean of participant idea-idea scores for each idea} \\
        & $\phi_1$ & Principal eigenvector operator \\
        \small{Post-pairwise-aggregate transform} & $F_{I\times I}$ & \small{Non-specific post-pairwise-aggregate transform} \\
        &$\rm Id$& Identity function\\
        & $\nu_{L^1}$ & $L^1$-normalisation of vector
        \\\bottomrule
    \end{tabular}
    \caption{Notation adopted for the aggregate idea rating}
    \label{notationairtable}
\end{table}

\subsubsection{Pairwise idea evaluation}\label{pair} When the evaluation cardinality of an idea equals $2$, the AIR takes the form $(S_{I\times I};A_{I\times I};F_{I\times I};A_I;F_I)$ where \begin{align*}(S_{I\times I};A_{I\times I};F_{I\times I};A_I;F_I):=(&\text{pairwise scoring function}; \text{pairwise-aggregate function};\\&\text{post-pairwise-aggregate transform};\text{aggregate function};\\&\text{post-aggregate transform}).\end{align*}
The pairwise scoring function $S_{I\times I}$ converts each pair of ideas $(I_r,I_{r'})\in I$ to a vector of individual participant scores, with length equal to the number of participants who evaluated the pair of ideas.

The pairwise-aggregate function $A_{I\times I}$ produces a pairwise-aggregate-level metric based on the individual participant scores for each pair of ideas. This means that there will be $N(N-1)/2$ pairwise-aggregate-level values, one for each distinct pair of ideas. The post-pairwise-aggregate transform is defined analogously to the post-aggregate transform in Section \ref{npair}.

The aggregate function $A_I$ produces an aggregate-level metric for each idea, by aggregating the metrics of all idea pairs that contain that idea. For instance, if $A_I$ denotes the mean function then for idea $r$, the function $S_{I\times I};A_{I\times I};F_{I\times I};A_I$ computes the average value (over $r'$) of $S_{I\times I};A_{I\times I};F_{I\times I}$ for each pair $(I_r,I_{r'})$. Note that in practice, each participant usually only scores pairs $(I_r,I_{r'})$ such that $r>r'$ to avoid duplication, since the prioritisation method would usually prespecify that when $r<r'$, the score of $(I_r,I_{r'})$ would be an additive inverse (Section \ref{pcm}) or multiplicative inverse (Section \ref{ahp}) of the score of $(I_{r'},I_r)$. Lastly, the post-aggregate transform $F_I$ is a function that modifies the aggregate-level metric. Examples are provided in Table \ref{notationairtable}.
 
\subsection{Aggregate Criterion Rating for Evaluation (ACRE)}\label{acre} The aggregate criterion rating for evaluation (ACRE) is itself a composite function that mathematically describes how criteria are weighted, starting from the level of the individual participant. The structure of ACRE is analogous to that of AIR, so the details will not be elaborated here. When $M=1$, the ACRE is simply the identity function $\mathrm{Id}$.

\subsubsection{Non-pairwise criterion evaluation}\label{npacre} When the evaluation cardinality of a criterion is $1$ or $M$, the ACRE takes the form $(S_C;A_C;F_C)$ where $$(S_C;A_C;F_C):=(\text{weight function}; \text{aggregate(C) function}; \text{post-aggregate(C) transform}).$$ The weight function $S_C$ converts each criterion in $C$ to a vector of individual participant scores, with length equal to the number of participants who evaluated the criterion. The functions $A_C$ and $F_C$ for criteria are defined analogously to $A_I$ and $F_I$ in Section \ref{npair}. The notation in Table \ref{notationairtable} may also be used for the ACRE.

\subsubsection{Pairwise criterion evaluation}\label{pacre} When the evaluation cardinality of a criterion equals $2$, the ACRE takes the form $(S_{C\times C};A_{C\times C};F_{C\times C};A_C;F_C)$ where \begin{align*}(S_{C\times C};A_{C\times C};F_{C\times C};A_C;F_C):=(&\text{pairwise weight function}; \text{pairwise-aggregate(C) function};\\&\text{post-pairwise-aggregate(C) transform};\\&\text{aggregate(C) function};\text{post-aggregate(C) transform}).\end{align*} The definitions are analogous to those in Section \ref{pair}, extended to criteria evaluation.

\subsection{Structural Modifications}\label{mods} The PAS structure in (\ref{pasdefeqn}) may be modified in three ways:
\begin{itemize}
    \item \textit{G-modification}: modification to the idea generation step. For instance, the PAS \begin{align}\left\langle\begin{matrix}G_I;\eta_I;\mathrm{AIR}_{e_I}\\C\triangleleft\mathrm{ACRE}_{e_C}\end{matrix}\right\rangle;F_{I,C};R\quad\text{which yields}\quad\left\langle\begin{matrix}I\triangleleft\mathrm{AIR}_{e_I}\\C\triangleleft\mathrm{ACRE}_{e_C}\end{matrix}\right\rangle;F_{I,C};R\end{align} is G-modified. Here, $G_I$ denotes the idea generation function to generate the initial set of ideas $I^0$, and $\eta_I$ is a qualitative consensus operator that denotes refinement of $I^0$ involving deliberation among participants. $I$ therefore denotes the refined set of ideas to be evaluated. This example is a direct translation of the optional step in step (1) of Procedure \ref{ideaprocedure}.
    \item \textit{E-modification}: modification to the idea evaluation step. For instance, the PAS \begin{align}\left\langle\begin{matrix}G_I;\mathrm{AIR}_{e_I}\\C\triangleleft(S_C^X;A_C;F_C)_{e_C}\end{matrix}\right\rangle;F_{I,C};R\end{align} is E-modified. Here, the superscript $X$ means that the weighting of criteria may not necessarily be performed by those who evaluate the ideas (an external group may weight the criteria). This example is a direct translation of the optional step in step (2) of Procedure \ref{ideaprocedure}.
    \item \textit{P-modification}: modification to the idea prioritisation step. For instance, the PAS \begin{align}\left(\left\langle\begin{matrix}G_I;\mathrm{AIR}_{e_I}\\C\triangleleft\mathrm{ACRE}_{e_C}\end{matrix}\right\rangle;F_{I,C};R;\eta_R;T_R\right)^L\label{3.4}\end{align} is P-modified. Here, $\eta_R$ is a collation operator that denotes the sharing of the collated set of prioritised ideas to all participants (which may include the aggregate score for each idea), and $T_R$ is a thresholding function that denotes the removal of items crossing (or not crossing) a prespecified threshold, prior to starting the next round of idea generation, evaluation and prioritisation. The superscript $L$ around the entire PAS denotes the total number of rounds of generation, evaluation and prioritisation, and is a direct translation of the optional step in step (3) of Procedure \ref{ideaprocedure}.
    
    \noindent
    A special case of the P-modified PAS in (\ref{3.4}) is \begin{align}\left(\left\langle\begin{matrix}(G_I)^1;\mathrm{AIR}_{e_I}\\C\triangleleft\mathrm{ACRE}_{e_C}\end{matrix}\right\rangle;F_{I,C};R;\eta_R;T_R\right)^L\label{3.5}\end{align} where the superscript $1$ around the bracketed $G_I$ is not a G-modification, but rather denotes that $G_I$ is only conducted in the first of $L$ rounds. This is useful as some multi-round methods (Section \ref{delphi}) use the same set of ideas after the first round, subject to meeting the threshold described by $T_R$, so no further idea generation is required.
\end{itemize}

\subsection{Scale Invariance}\label{invar} Before discussing examples of idea prioritisation methods in Section \ref{examples}, it will be useful to prove certain invariance properties of the PAS.
\begin{definition}\label{invarairdef}
    Two AIRs are $\rm P_I$-invariant if the lists of prioritised ideas from their respective PAS are ordered identically. In PAS without modifications, $\rm AIR\equiv_{P_I}AIR'$ if $$\left(\left\langle\begin{matrix}G_I;\mathrm{AIR}_{e_I}\\C\triangleleft\mathrm{ACRE}_{e_C}\end{matrix}\right\rangle;F_{I,C};R\right)=\left(\left\langle\begin{matrix}G_I;\mathrm{AIR'}_{e_I}\\C\triangleleft\mathrm{ACRE}_{e_C}\end{matrix}\right\rangle;F_{I,C};R\right).$$
\end{definition}

\begin{definition}\label{invaracredef}
    Two ACREs are $\rm P_C$-invariant if the lists of prioritised ideas from their respective PAS are ordered identically. In PAS without modifications, $\rm ACRE\equiv_{P_C}ACRE'$ if $$\left(\left\langle\begin{matrix}G_I;\mathrm{AIR}_{e_I}\\C\triangleleft\mathrm{ACRE}_{e_C}\end{matrix}\right\rangle;F_{I,C};R\right)=\left(\left\langle\begin{matrix}G_I;\mathrm{AIR}_{e_I}\\C\triangleleft\mathrm{ACRE'}_{e_C}\end{matrix}\right\rangle;F_{I,C};R\right).$$
\end{definition}
\begin{lemma}\label{mainlemma} $(S_I;\mu;\operatorname{Id})\equiv_{\rm P_I}(S_I;\alpha\mu;\operatorname{Id})$ and $(S_I;\mu;F_I)\equiv_{\rm P_I}(S_I;\mu;\alpha F_I)$ for any positive constant $\alpha$ if $F_{I,C}=\operatorname{Id}$ or $F_{I,C}=\mu_{I,C}$. \end{lemma}
\begin{proof}
    The map $\mu\mapsto\alpha\mu$ inflates the aggregate score of each idea by the same multiple. Since ACRE is fixed, as long as $F_{I,C}$ satisfies the relation $\operatorname{sign}(F_{I,C}(\alpha x,z)-F_{I,C}(\alpha y,z))=\operatorname{sign}(F_{I,C}(x,z)-F_{I,C}(y,z))$, the PAS using AIR $(S_I;\mu;\operatorname{Id})$ will yield the same priorities as that using AIR $(S_I;\alpha\mu;\operatorname{Id})$. It is clear that both $\mathrm{Id}$ and $\mu_{I,C}$ satisfy this relation. An analogous argument applies to prove $(S_I;\mu;F_I)\equiv_{\rm P_I}(S_I;\mu;\alpha F_I)$.
\end{proof}

\noindent
The results below are immediate consequences of Lemma \ref{mainlemma}.
\begin{corollary}\label{corollary}
   $(S_I;\mu;\operatorname{Id})\equiv_{\rm P_I}(S_I;\Sigma;\operatorname{Id})$ if $F_{I,C}=\operatorname{Id}$ or $F_{I,C}=\mu_{I,C}$.
\end{corollary}
\begin{corollary}\label{sublemma} $(S_I;\mu;\mathrm{Id})\equiv_{\rm P_I}(\alpha S_I;\mu;\mathrm{Id})$ for any positive constant $\alpha$ if $F_{I,C}=\operatorname{Id}$ or $F_{I,C}=\mu_{I,C}$. \end{corollary}

\section{Examples: Idea Prioritisation Methods Based on Group Decision-Making}\label{examples}
In this section, the idea-criteria evaluability and prioritisation attainment sequence will be computed for each method listed in Table \ref{exampletable}. The methods were selected from Table 1 of Rudan and Sheikh\cite{rudan2025ideometrics}, and are presented and discussed roughly in the order of complexity of their PAS.
\begin{table}[htbp]
    \centering
    \begin{tabular}{rcl}\toprule
       Method  & Evaluability & Aggregate Idea Rating \\\midrule
       Multi-voting & $N/1$ & $([V]_0;\mu;\mathrm{Id})$\\
       Nominal group technique & $N/1$ & $([N];\mu;\mathrm{Id})$\\
       Delphi process with ranking rounds & $N/1$ & $([N];\mu;\operatorname{Id})$\\
       Delphi process with rating rounds & $1/1$ & $([V];m;\operatorname{Id})$\\
       RAND/UCLA appropriateness method & $1/1$ & $([9];(m,{\bf h});(T,T'))$\\
       Thurstone's paired comparison method  & $2/1$ & $(\mathbbm1;\mu;\Phi^{-1};\mu;\mathrm{Id})$\\
       Group Analytic Hierarchy Process & $2/M/2$ & $((\mathbbm1;[9]);\mathrm{GM};\mathrm{Mat}^{\rm AHP}_N;\phi_1;\nu_{L^1})$\\
      \small{Child Health and Nutrition Research Initiative} & $1/M/M$ & $([2]_0;\mu;\mathrm{Id})$ \\\bottomrule
    \end{tabular}
    \caption{Idea-criteria evaluabilities and aggregate idea ratings of selected idea prioritisation methods. Notation is based on \textsc{Table} \ref{notationairtable}.}
    \label{exampletable}
\end{table}
\subsection{Multi-Voting}\label{multivoting} Multi-voting is an approach used for fast group decision-making \cite{rudan2025ideometrics, suggs2021identifying}. The procedure is as follows:
\begin{enumerate}
    \item Each participant $U_i$ is given a limited number of votes $V$ to select their preferred ideas out of a possible $N$ ideas. Usually, there is no restriction on how many votes may be allocated to an idea, as long as the total does not exceed $V$.
    \item The score of idea $I_r$ is the total number of votes received for that idea. A higher score indicates a higher priority.
    \item When the set of ideas is large, steps (1) and (2) may be repeated only for the top set of ideas, or the set of ideas that surpassed a certain number of votes. The participants may see the aggregate votes per idea in the current round prior to starting the next round. Further rounds may be conducted as required; multi-voting usually consists of two or three rounds\cite{blocker2026systematized}.
\end{enumerate}

\begin{result}
Multi-voting is $N/1$-evaluable and satisfies \begin{align}\left(\left\langle\begin{matrix} 
I\triangleleft([V]_0;\mu;\mathrm{Id})_N\\ 
\mathrm{Id}\end{matrix}\right\rangle;\mathrm{Id};R;\eta_R;T_R\right)^L\end{align}
\end{result}
\begin{proof}[Explanation]
    The evaluation cardinality of an idea is $N$ as all ideas presented would have to be considered (whether directly or indirectly) to make an informed allocation of votes. The number of criteria is 1 by default as there is only the non-specific criterion of preference. As such, multi-voting is $N/1$-evaluable with PAS structure $\left\langle\begin{matrix}I\triangleleft\mathrm{AIR}_N\\\mathrm{Id}\end{matrix}\right\rangle;\mathrm{Id};R$. Note that the PAS structure $\left\langle\begin{matrix}G_I;\mathrm{AIR}_N\\\mathrm{Id}\end{matrix}\right\rangle;\mathrm{Id};R$ does not apply here as the idea generation process is not a component intrinsic to steps (1)--(3). The aggregate idea rating (AIR) is composed of the scoring function $S_I=[V]_0$ (as a participant may assign to an idea any number of votes between $0$ and $V$ inclusive), the aggregate function $A_I=\Sigma$ (as votes per idea are summed across participants), and the post-aggregate transform $F_I$ is the identity function as prioritisation ($R$) of the ideas is based solely on the summed votes. By Corollary \ref{corollary}, $([V]_0;\Sigma;\mathrm{Id})\equiv_{\rm P_I}([V]_0;\mu;\mathrm{Id})$. To fulfil step (3), the P-modifications $R\mapsto(R;\eta_R;T_R)$ and $\mathrm{PAS}\mapsto(\mathrm{PAS})^L$ where $L=2$ or $3$ are made, since the prioritised ideas are collated and presented to participants ($\eta_R$), from which lower-ranked ideas are excluded ($T_R$) before starting the next round (notation explained in Section \ref{mods}).
\end{proof}

Variations to multi-voting include restriction to a maximum of one vote per idea \cite{venema2024limited} (limited voting) with AIR $(\mathbbm1;\mu;\mathrm{Id})$, or restriction to a single round \cite{saem2018establishing} with no P-modification required.

\subsection{Nominal Group Technique (NGT)}\label{ngt} The nominal group technique\cite{van1971nominal} is a consensus method that allows for face-to-face discussion of ideas prior to their evaluation. The procedure is as follows:
\begin{enumerate}
    \item Each participant $U_i$ generates an initial set of ideas silently, without the influence of other participants.
    \item Each participant shares with all participants one of their ideas, which the facilitator of the session records for everyone to see. This process repeats until no further ideas are suggested, so that all proposed ideas are recorded.
    \item The ideas are refined and more clearly understood through discussion and clarification among participants. Refinement may include exclusion, modification and grouping of certain ideas.\cite{mcmillan2016use}
    \item Each participant ranks each refined idea uniquely from 1 to $N$ (the total number of refined ideas), without the influence of other participants.
    \item The score of refined idea $I_r$ is the sum of its rank across all participants. A higher score indicates a higher priority.
\end{enumerate}
\begin{result}
    Nominal group technique is $N/1$-evaluable and satisfies \begin{align}\left\langle\begin{matrix} 
G_I;\eta_I;([N];\mu;\mathrm{Id})_N\\\mathrm{Id}\end{matrix}\right\rangle;\mathrm{Id};R\end{align}
\end{result}
\begin{proof}[Explanation]
   The evaluation cardinality of an idea is $N$ since the rating of an idea is dependent on all the other ideas. The number of criteria is 1 by default. As such, the nominal group technique is $N/1$-evaluable with PAS structure $\left\langle\begin{matrix}G_I;\mathrm{AIR}_N\\\mathrm{Id}\end{matrix}\right\rangle;\mathrm{Id};R$. The aggregate idea rating (AIR) is composed of the scoring function $S_I=[N]$ (as a participant may assign to an idea any integer between $1$ and $N$ inclusive, provided it has not already been assigned to another idea), the aggregate function $A_I=\Sigma$ (as the participant scores are summed for each idea), and the post-aggregate transform $F_I$ is the identity function as prioritisation ($R$) of the ideas is based solely on the summed ranks. By Corollary \ref{corollary}, $([N];\Sigma;\mathrm{Id})\equiv_{\rm P_I}([N];\mu;\mathrm{Id})$. The G-modification $G_I\mapsto G_I;\eta_I$ is made (notation explained in Section \ref{mods}) since steps (1) and (2) give rise to the full set of raw ideas $I^0$, and step (3) refines $I^0$ through participant deliberation ($\eta_I$).
\end{proof}                    
Variations to the nominal group technique include multi-round participation\cite{mcmillan2016use} with P-modifications $R\mapsto(R;\eta_R;\mathrm{Id})$ with $\mathrm{PAS}\mapsto(\mathrm{PAS})^L$, and NGT-multi-voting composition \cite{mustafa2025establishing}.
\subsection{Delphi Process}\label{delphi} The Delphi process with ranking rounds is a consensus-based idea prioritisation method that involves repeated ranking of ideas with the goal of convergence of ranks\cite{schmidt1997managing,okoli2004delphi}. The procedure is as follows:
\begin{enumerate}
    \item Each participant $U_i$ brainstorms and proposes a set of ideas.
    \item The proposed ideas are restructured and/or refined by an external panel (usually led by the study team).
    \item Each participant ranks each refined idea uniquely from 1 to $N$ (the total number of refined ideas), without the influence of other participants.
    \item The mean rank of refined idea $I_r$ across all participants is such that a lower value indicates a higher priority.
    \item The aggregate ranking results are shared among all participants and an idea may be removed if its rank crosses a prespecified consensus threshold.
    \item This ranking process is repeated, and the finalised rank of an idea is computed in the final round. The number of rounds should be prespecified in the study protocol.
\end{enumerate}
\begin{subresults}
\begin{subresult}
    Delphi process with ranking rounds is $N/1$-evaluable and satisfies \begin{align}\left(\left\langle\begin{matrix}(G_I)^1;(\eta_I^X)^1;([N];\mu;\operatorname{Id})_N\\\mathrm{Id}
\end{matrix}\right\rangle;\mathrm{Id};R;\eta_R;T_R\right)^L\end{align}
\end{subresult}
\begin{proof}[Explanation]
    The evaluation cardinality of an idea is $N$ since the rating of an idea is dependent on all the other ideas. The number of criteria is 1 by default. As such, the Delphi process with ranking rounds is $N/1$-evaluable with PAS structure $\left\langle\begin{matrix}G_I;\mathrm{AIR}_N\\\mathrm{Id}\end{matrix}\right\rangle;\mathrm{Id};R$. The aggregate idea rating (AIR) is composed of the scoring function $S_I=[N]$ (as a participant may assign to an idea any integer between $1$ and $N$ inclusive, provided it has not already been assigned to another idea), the aggregate function $A_I=\mu$ (as the mean participant rank for each idea is computed), and the post-aggregate transform $F_I$ is the identity function as prioritisation ($R$) of the ideas is based solely on the mean rank. The G-modification $G_I\mapsto G_I;\eta_I^X$ is made (notation explained in Section \ref{mods}) as step (1) yields $G_I;\eta_I$ and step (2) adds the superscript $X$. The P-modifications $R\mapsto(R;\eta_R;T_R)$ and $\mathrm{PAS}\mapsto(\mathrm{PAS})^L$ are made, since the prioritised ideas are collated and presented to participants ($\eta_R$), from which ideas that did not surpass a prespecified threshold are excluded ($T_R$) before starting the next round. The superscripts of $1$ around the bracketed $G_I$ and $\eta_I^X$ are explained in $(\ref{3.5})$, since later Delphi rounds do not necessarily involve generation of new ideas.
\end{proof} Note that \textbf{PAS 2} (NGT) and \textbf{PAS 3a} (Delphi ranking) without modifications are identical. Furthermore, a Delphi study may include evaluation of an idea against multiple criteria (for instance, one question for each criterion), but because weighting of criteria is not usually a component of the Delphi method itself, the idea-criteria evaluability is stated as $N/1$ rather than $N/M/\cdot$. 

Variations to the Delphi process with ranking rounds include the use of the median rather than the mean as the aggregate function\cite{henschke2007low}, the Delphi process with rating rounds\cite{del2023rating} and Delphi rating-NGT composition\cite{cook2007defining}. In the Delphi rating variation, the initial generation of ideas may be literature-driven rather than participant-driven, and Likert scales may be used in place of ranks\cite{chuan2019research}, so that its PAS is as follows:

\begin{subresult} Delphi process with rating rounds is $1/1$-evaluable and satisfies
    \begin{align}
    \left(\left\langle\begin{matrix}(G_I)^1;([V];m;\operatorname{Id})_1\\\mathrm{Id}
\end{matrix}\right\rangle;\operatorname{Id};R;\eta_R;T_R\right)^L
\end{align} where $[V]=\{1,\cdots,V\}$ is the Likert scale.
\end{subresult} Note that this PAS applies only to Delphi rating studies with a prioritisation goal; some Delphi processes with rating rounds may have an evaluation goal only\cite{lo2026recommendations,manyara2024reporting}.
\end{subresults}
\subsection{RAND/UCLA Appropriateness Method}\label{rand} The RAND/UCLA appropriateness method\cite{brook1986method} was published in 1986 to describe a group decision-making approach of assessing the appropriateness of certain medical interventions within a list of proposed indications (termed ``ideas'' for the purpose of this paper). The procedure is as follows:
\begin{enumerate}
    \item Each participant $U_i$ scores the appropriateness of each proposed idea on an integer scale from 1 to 9, where 1 indicates ``extremely inappropriate'', 5 indicates ``equivocal'' and 9 indicates ``extremely appropriate''\cite{brook1986method}.
    \item For each idea, the scores are aggregated as a frequency distribution that is presented to all participants to aid their discussions prior to starting the second round. These discussions may include restructuring and refinement of the proposed ideas, which in turn may involve the grouping, removal or addition of some ideas.
    \item In the second round, each participant scores the appropriateness of each of the refined ideas on the same integer scale from 1 to 9.
    \item For each idea, the scores are aggregated in two ways: as a median score, and as a frequency distribution. Each idea is evaluated according to the following rules:
    \begin{enumerate}
         \item An idea is ``clearly appropriate'' if its median score lies between 7 and 9 inclusive, and is without disagreement. Four different definitions of disagreement were proposed\cite{brook1986method}, labelled D9S, D9R, D7S and D7R. All four definitions were based on the frequency distribution of each idea, there was no discussion of which definition should ideally be used.
         \item An idea is ``clearly inappropriate'' if its median score lies between 1 and 3 inclusive, and is without disagreement.
         \item Otherwise, the appropriateness of an idea is inconclusive.
    \end{enumerate}
\end{enumerate}
One interpretation of ``priority'' in this setting is that an idea considered appropriate would be ordered higher than an idea considered inappropriate, with ideas of inconclusive appropriateness ordered somewhere in the middle. It may be argued that the RAND/UCLA appropriateness method is not a prioritisation method in its strictest sense due to the broad categorisation of ideas; for instance, a large number of ideas may be classed as appropriate (the highest ``priority'') with no finer grading of those ideas. However, this method is included here due to its classification as an idea prioritisation method in Rudan and Sheikh\cite{rudan2025ideometrics} (defined as a method that ``selects the most promising ideas for action, investment or further study''\cite{rudan2025ideometrics}).
\begin{result}
    RAND/UCLA appropriateness method is $1/1$-evaluable and satisfies \begin{align}\left\langle\begin{matrix}G_I;[9];{\bf h};\eta_I;([9];(m,{\bf h});(T, T'))_1\\\mathrm{Id}
\end{matrix}\right\rangle;\operatorname{Id};R
\end{align}
\end{result}
\begin{proof}[Explanation]
    The evaluation cardinality of an idea is $1$ as each idea is evaluated independent of other ideas. The number of criteria is 1 by default as there is only the criterion of appropriateness. As such, the RAND/UCLA appropriateness method is $1/1$-evaluable with PAS structure $\left\langle\begin{matrix}G_I;\mathrm{AIR}_1\\\mathrm{Id}\end{matrix}\right\rangle;\mathrm{Id};R$. Since the first round of the method does not involve prioritisation (classification of appropriateness), steps (1) and (2) are regarded as G-modifications that determine the core set of ideas used for prioritisation in the second round. The overall G-modification is $G_I\mapsto(G_I;[9];{\bf h};\eta_I)$ since each idea in the proposed set of ideas (generated from $G_I$) is scored from 1 to 9 inclusive, and the frequency distribution ${\bf h}$ of those scores is computed for each idea. The frequency distributions are shared among all participants which may help inform the restructuring and refining of the proposed ideas ($\eta_I$).
    
    The aggregate idea rating (AIR) is therefore constructed by steps (3) and (4). It is composed of the scoring function $S_I=[9]$ (as the appropriateness score is an integer between 1 and 9 inclusive) and the aggregate function $A_I=(m,{\bf h})$ as the median score and the frequency distribution are both used in evaluation. The notation for $A_I$ denotes a tuple of two functions: the median $m$ and the frequency distribution $\bf h$. This is followed by the post-aggregate transform $F_I=(T,T')$ where $T$ is a thresholding function on the first term of $A_I$ (the median), and $T'$ is a thresholding function on the second term of $A_I$ (the frequency distribution), using the same tuple notation as for $A$. The definitions of $T$ and $T'$ are as stated in step (4a). As such, $\operatorname{AIR}=([9];(m,{\bf h});(T,T'))$. The prioritisation operator $R$ combines the outputs of $T$ and $T'$ to yield an overall ordinal output as described in steps (4a)--(4c): ``clearly appropriate'', ``clearly inappropriate'' and ``inconclusive.''
\end{proof} Variations to the RAND/UCLA appropriateness method include the development of a new metric of disagreement\cite{fitch2000rand} and RAND/UCLA-Delphi composition\cite{de2020development}.
\subsection{Thurstone's Paired Comparison Method}\label{pcm} In 1927, Thurstone\cite{Thurstone1927} proposed a psychophysical ``law of comparative judgement'' to assess how a set of $N$ stimuli was perceived by an individual, by means of exhaustive repeated pairwise comparisons between stimuli. This was achieved by first prespecifying the attribute to be perceived across all comparisons, from which the following steps can be conducted:
\begin{enumerate}
  \item[(i)] Given a distinct pair of stimuli, the participant decides on the stimulus perceived to carry the greatest value of the attribute.
  \item[(ii)] With the same pair of stimuli, this is repeated $n-1$ times. The purpose of repetition is to elicit the variation in the participant's perception. In total, the participant makes $n$ perceived decisions, of which some are in favour of one stimuli, and the remainder in favour of the other. The respective relative proportion (out of $n$) for each stimulus can then be directly computed.
  \item[(iii)] Steps (i) and (ii) are repeated for all other distinct pairs of stimuli. This means that the empirical probability $\operatorname{Pr}(\operatorname{stimulus} r>\operatorname{stimulus} r')$ can be computed for all $r$ and $r'$ such that $r>r'$ and $1\le r,r'\le N$.
  \item[(iv)] The law of comparative judgement between stimuli $r$ and $r'$ is defined by \begin{equation}
      \operatorname{SV}_r-\operatorname{SV}_{r'}=\Phi^{-1}(\operatorname{Pr}(\operatorname{stimulus} r>\operatorname{stimulus} r'))\sqrt{\sigma_r^2+\sigma_{r'}^2-2\xi\sigma_r\sigma_{r'}}\label{lcj}
  \end{equation} where $\operatorname{SV}_r$ denotes the psychological scale value of stimulus $r$, $\Phi^{-1}$ denotes the inverse cumulative distribution function of the standard Normal distribution, $\sigma_r^2$ denotes the unobserved variance in the perceived value of the attribute for stimulus $r$, and $\xi$ denotes a measure of correlation between the two stimuli deviations.
\end{enumerate}
Thurstone \cite{Thurstone1927} considered five particular cases based on (\ref{lcj}), of which only Case V was independent of the parameters $\sigma$ and $\xi$. It is therefore unsurprisingly that Case V is commonly used in practice \cite{mosteller1951remarks, krabbe2008thurstone} given that $\sigma_r$ and $\xi$ cannot be readily estimated. By assuming that $\sigma_r$ is constant in $r$, and that $\xi=0$, the right-hand side of (\ref{lcj}) reduces to $\Phi^{-1}(\operatorname{Pr}(\operatorname{stimulus} r>\operatorname{stimulus} r'))\sigma_r\sqrt2$. Without loss of generality, the equivalence $\sigma_r\equiv1$ can be made so that step (iv) for Case V becomes
\begin{enumerate}
    \item[(iv*)] The law of comparative judgement between stimuli $r$ and $r'$ is defined by \begin{equation}
      \operatorname{SV}_r-\operatorname{SV}_{r'}=\Phi^{-1}(\operatorname{Pr}(\operatorname{stimulus} r>\operatorname{stimulus} r'))\sqrt2.\label{lcjv}
  \end{equation} 
\end{enumerate}

The steps discussed thus far apply only to a single participant. The relevance of Thurstone's paired comparison method to the group-based idea prioritisation theme of this article in fact stems from Case II, in which Thurstone \cite{Thurstone1927} proposed a modification of steps (i) and (ii) to a group of $n$ participants, as follows:
\begin{enumerate}
    \item[(i*)] Given a distinct pair of stimuli, each of the $n$ participants decides on the stimulus perceived to carry the greatest value of the attribute.
    \item[(ii*)] This is done only once per participant, so that the relative proportion (out of $n$) for a stimulus is simply the proportion of participants in favour of that stimulus.
\end{enumerate}

Steps (i*), (ii*), (iii) and (iv*) now form an operational, group-based paired comparison method. The remaining step in the context of idea prioritisation is to determine the rankings of the values $\operatorname{SV}_r$ in (\ref{lcjv}). In a later publication, Thurstone \cite{thurstone1932stimulus} proposed a simple averaging approach where \begin{equation}
    \operatorname{SV}_r=\frac{\sqrt2}N\sum_{r'}\Phi^{-1}(\operatorname{Pr}(\operatorname{stimulus} r>\operatorname{stimulus} r')).\label{svr}
\end{equation}

The idea prioritisation procedure for Thurstone's paired comparison method (Case II+V) can now be stated:
\begin{enumerate}
    \item Given a set of $N$ ideas denoted $I$, generate all pairs of ideas $(I_r,I_{r'})$ such that $r>r'$ and $1\le r,r'\le N$.
    \item Given a set of $n$ participants denoted $U$, each participant $U_i$ rates each pair of ideas $(I_r,I_{r'})$ such that $U_i(I_r,I_{r'})=1$ if $I_r$ is preferred over $I_{r'}$ and $0$ vice versa.
    \item For each pair of ideas, the empirical probability $\operatorname{Pr}(I_r>I_{r'})=\#\{U_i(I_r,I_{r'})=1\}/n$ represents the proportion of participants who preferred $I_r$ over $I_{r'}$.
    \item For each pair of ideas, the scale difference between $I_r$ and $I_{r'}$ is computed as $\operatorname{SV}_r-\operatorname{SV}_{r'}=\Phi^{-1}(\operatorname{Pr}(I_r>I_{r'}))\sqrt2$.
    \item[(5)] For each idea $I_r$, its ranking is calculated from the mean value of the scale differences between $I_r$ and each $I_{r'}$ with $r'\ne r$; that is \begin{equation}
        \operatorname{SV}_r=\frac{\sqrt2}N\sum_{r'\ne r}\Phi^{-1}(\operatorname{Pr}(I_r>I_{r'}))
    \end{equation} which is equivalent to (\ref{svr}). A larger $\operatorname{SV}_r$ indicates a higher priority for idea $I_r$.
\end{enumerate}
\begin{result}
    Thurstone's paired comparison method (Case II+V) is $2/1$-evaluable and satisfies \begin{align}\left\langle\begin{matrix}I\triangleleft(\mathbbm1;\mu;\Phi^{-1};\mu;\mathrm{Id})_2\\\mathrm{Id}
\end{matrix}\right\rangle;\mathrm{Id};R\end{align}
\end{result}
\begin{proof}[Explanation]
    The evaluation cardinality of an idea is $2$ due to the pairwise nature of each comparison. The number of criteria is $1$ by default as there is only the non-specific criterion of preference. As such, Thurstone's paired comparison method (case II + case V) is $2/1$-evaluable, with PAS structure $\left\langle\begin{matrix}I\triangleleft\mathrm{AIR}_2\\\mathrm{Id}\end{matrix}\right\rangle;\mathrm{Id};R$. Note that the PAS structure $\left\langle\begin{matrix}G_I;\mathrm{AIR}_2\\\mathrm{Id}\end{matrix}\right\rangle;\mathrm{Id};R$ does not apply here as the idea generation process is not a component intrinsic to steps (1)--(5). Based on Section \ref{pair}, the aggregated idea rating (AIR) is composed of the pairwise scoring function $S_{I\times I}=\mathbbm1$, based on which the participant scores are then aggregated to compute the pairwise proportions ($A_{I\times I}=\mu$). The pairwise-post-aggregate transform is $F_{I\times I}=\Phi^{-1}$ (by Lemma \ref{mainlemma} with $\alpha=\sqrt2$). The aggregate function is $A_I=\mu$ as the average scale difference is computed for each idea, with no further transforms required for prioritisation. Therefore, $\operatorname{AIR}\equiv_{\rm P_I}(\mathbbm1;\mu;\Phi^{-1};\mu;\mathrm{Id})$.
\end{proof}

\subsection{Group Analytic Hierarchy Process (Group AHP)}\label{ahp} In the 1970s, Saaty \cite{saaty1987analytic} proposed the analytic hierarchy process (AHP) to prioritise a set of ideas through exhaustive pairwise comparisons of ideas against several criteria. In its basic formulation, the AHP may be performed by one participant only. The extension of the AHP to group decision-making was termed group AHP, and its procedure is as follows:

\begin{itemize}
    \item[] \textit{Idea evaluation}
    \begin{enumerate}
        \item Given a set of $N$ ideas denoted $I$, generate all pairs of ideas $(I_r,I_{r'})$ such that $r>r'$ and $1\le r,r'\le N$.
        \item Given $M$ criteria, each participant $U_i$ evaluates each pair $(I_r,I_{r'})$ against each criterion in two steps:
        \begin{enumerate}
            \item deciding which idea is more important, and
            \item scoring the more important idea on an integer scale from 1 to 9 inclusive, based on Table 1 of Saaty\cite{saaty1987analytic}. A value of $1$ indicates the two ideas are equally important, whereas a value of $9$ indicates the more important idea is of ``extreme importance'' relative to the other idea.
        \end{enumerate}  For each criterion, the scoring satisfies the property $U_i(I_r,I_{r'})\times U_i(I_{r'},I_r)=1$, so that if $I_{r'}$ were more important than $I_r$, the value of $U_i(I_r,I_{r'})$ would be a unit fraction.
        \item For each criterion, a matrix of dimension $N\times N$ is created, where the element in its $r$th row and $(r')$th column equals the geometric mean of $U_i(I_r,I_{r'})$ across all participants. The diagonal elements of the matrix all have value $1$. Justifications for using the geometric mean may be found in Acz{\'e}l and Saaty\cite{aczel1983procedures}.
        \item For each criterion, the normalised principal eigenvector of the matrix is a vector of length $N$ such that a larger value in its $r$th entry indicates a higher priority for idea $r$ with respect to that criterion only.
        \item A matrix of dimension $N\times M$ is created such that its $j$th column is the normalised principal eigenvector for criterion $C_j$.
        \item This matrix is multiplied by the vector of criterion weights of length $M$ (normalised principal eigenvector computed in step (4) of \textit{Criterion weighting} below) to obtain a vector of length $N$ such that the $r$th entry of this vector is the overall score of idea $I_r$ across all criteria. A higher score indicates a higher priority.
    \end{enumerate}
    \item[]
    \item[] \textit{Criterion weighting}
    \begin{enumerate}
        \item Given a set of $M$ criteria denoted $C$, generate all pairs of ideas $(C_j,C_{j'})$ such that $j>j'$ and $1\le j,j'\le M$.
        \item Each participant $U_i$ evaluates each pair $(C_j,C_{j'})$ by importance in two steps:
        \begin{enumerate}
            \item deciding which criterion is more important, and
            \item scoring the more important criterion on an integer scale from 1 to 9 inclusive, based on Table 1 of Saaty\cite{saaty1987analytic}. A value of $1$ indicates the two criteria are equally important, whereas a value of $9$ indicates the more important criterion is of ``extreme importance'' relative to the other criterion.
        \end{enumerate} The scoring satisfies the property $U_i(C_j,C_{j'})\times U_i(C_{j'},C_j)=1$, so that if $C_{j'}$ were more important than $C_j$, the value of $U_i(C_j,C_{j'})$ would be a unit fraction.
        \item A matrix of dimension $M\times M$ is created, where the element in its $j$th row and $(j')$th column equals the geometric mean of $U_i(C_j,C_{j'})$ across all participants. The diagonal elements of the matrix all have value $1$.
        \item The normalised principal eigenvector of the matrix is a vector of length $M$ such that its $j$th entry is the weight of criterion $C_j$.
    \end{enumerate}
\end{itemize}
\begin{result}
    Group AHP is $2/M/2$-evaluable and satisfies \begin{align}\left\langle\begin{matrix}I\triangleleft((\mathbbm1;[9]);\mathrm{GM};\mathrm{Mat}^{\rm AHP}_N;\phi_1;\nu_{L^1})_2\\C\triangleleft((\mathbbm1;[9]);\mathrm{GM};\mathrm{Mat}^{\rm AHP}_M;\phi_1;\mathrm{Id})_2\end{matrix}\right\rangle;\mu_{I,C};R\end{align}
\end{result}
\begin{proof}[Explanation]
    The evaluation cardinality of an idea is $2$ due to the pairwise nature of each comparison. The number of criteria is $M$ as multiple criteria are used. The evaluation cardinality of a criterion is $2$ as the criteria are weighted by way of pairwise comparisons by each participant. As such, group AHP is $2/M/2$-evaluable, with PAS structure $\left\langle\begin{matrix}I\triangleleft\mathrm{AIR}_2\\C\triangleleft\mathrm{ACRE}_2\end{matrix}\right\rangle;F_{I,C};R$. Note that the PAS structure $\left\langle\begin{matrix}G_I;\mathrm{AIR}_2\\C\triangleleft\mathrm{ACRE}_2\end{matrix}\right\rangle;F_{I,C};R$ does not apply here as the idea generation process is not a component intrinsic to steps (1)--(6) of \textit{Idea evaluation}. The aggregate idea rating (AIR) is composed of the pairwise scoring function $S_{I\times I}=\mathbbm1;[9]$ (as each participant first selects the more important idea -- a binary choice -- then scores the more important idea using Saaty's scale\cite{saaty1987analytic}), the pairwise-aggregate function $A_{I\times I}=\operatorname{GM}$ (as the geometric mean score is computed), and the post-pairwise-aggregate transform $F_{I\times I}=\operatorname{Mat}_N^{\rm AHP}$ produces the square matrix of order $N$ in step (3) of \textit{Idea evaluation}. The aggregate function is $A_I=\phi_1$ (principal eigenvector of the aforementioned matrix), and the post-pairwise-aggregate transform $F_I=\nu_{L^1}$ normalises the principal eigenvector of idea scores for each criterion.
    
    The aggregate criterion rating for evaluation (ACRE) is composed of the pairwise weight function $S_{C\times C}\equiv S_{I\times I}$, the pairwise-aggregate(C) function $A_{C\times C}=\operatorname{GM}$, and the post-pairwise-aggregate(C) transform $F_{C\times C}=\operatorname{Mat}_M^{\rm AHP}$ produces the square matrix of order $M$ in step (3) of \textit{Criterion weighting}. The aggregate(C) function is $A_C=\phi_1$ (principal eigenvector of the aforementioned matrix) and the post-aggregate(C) transform $F_C=\nu_{L^1}$ normalises this principal eigenvector of criterion weights. For each idea, the function $F_{I,C}=\mu_{I,C}$ produces the overall score of each idea across all criteria, as step (6) of \textit{Idea evaluation} is simply a weighted average calculation. Therefore, $\operatorname{AIR}=((\mathbbm1;[9]);\mathrm{GM};\mathrm{Mat}^{\rm AHP}_N;\phi_1;\nu_{L^1})$ and $\operatorname{ACRE}\equiv_{\rm P_C}((\mathbbm1;[9]);\mathrm{GM};\mathrm{Mat}^{\rm AHP}_M;\phi_1;\operatorname{Id})$ using the pairwise $\rm P_C$ analogue of Lemma \ref{mainlemma} where $\alpha$ is the $L^1$-norm of the principal eigenvector of the matrix in step (3) of \textit{Criterion weighting}.
\end{proof}
Note that even though $$((\mathbbm1;[9]);\mathrm{GM};\mathrm{Mat}^{\rm AHP}_M;\phi_1;\nu_{L^1})\equiv_{\rm P_C}((\mathbbm1;[9]);\mathrm{GM};\mathrm{Mat}^{\rm AHP}_M;\phi_1;\operatorname{Id})$$ the AIR cannot achieve the same reduction due to step (5) of \textit{Idea evaluation}, since the normalisation constant is not necessarily the same for each column of the matrix in that step. That is, $$((\mathbbm1;[9]);\mathrm{GM};\mathrm{Mat}^{\rm AHP}_N;\phi_1;\nu_{L^1})\not\equiv_{\rm P_I}((\mathbbm1;[9]);\mathrm{GM};\mathrm{Mat}^{\rm AHP}_N;\phi_1;\operatorname{Id}).$$ Variations of the group AHP method include AHP-Delphi composition\cite{aoun2021hybrid} and AHP-NGT composition\cite{parthasarathy2014determining}.
\subsection{Child Health and Nutrition Research Initiative (CHNRI) Method}\label{chnri} The CHNRI method\cite{rudan2008setting} provides a consensus-based approach to quantitatively determine the top ideas that can tackle a given problem. The procedure is as follows:

\begin{enumerate}
    \item Each participant $U_i$ submits a set of ideas to address a target problem; the size of the set may be set as the same across all participants.
    \item A panel (usually distinct from the group of participants) deduplicates and restructures the full set of ideas collated across all participants, which leads to a set of unique ideas $I$.
    \item Each participant scores each idea $I_r$ as $0$ (disagree), $1$ (agree) or $0.5$ (neither) against each criterion $C_j$. In Rudan et al.\cite{rudan2008setting}, the criterion weights were calculated as follows, using expert input:
    \begin{enumerate}
        \item Each expert $i'$ distributed a total score of 100 across $M$ criteria, so that $\sum_j(S_C)_{ji'}=100$. A larger $(S_C)_{ji'}$ for a given criterion $C_j$ indicates a greater weight attached to it.
        \item The weight of criterion $C_j$ is its mean score across all experts.
    \end{enumerate} 
    \item For each idea $I_r$, the mean score for each criterion $C_j$ across all participants is computed as $\sum_iS_{rji}/n$. If $n'$ participants did not provide a score for $I_r$ (given criterion $C_j$), the computation of the mean score is adjusted accordingly as $\sum_iS_{rji}/(n-n')$ where $S_{rji'}$ would be $0$ by default if $U_{i'}$ did not provide a score.
    \item For each idea, the overall weighted score (Research Priority Score) is computed as the criterion-weighted mean score $\sum_j\left(w_j\sum_iS_{rji}\right)/\sum_j(w_jn)$. The computation would be adjusted analogously to that in step (4) in the event of missing scores. A higher Research Priority Score indicates a higher priority.
\end{enumerate}
\begin{result}
    CHNRI method is $1/M/M$-evaluable and satisfies \begin{align}\left\langle\begin{matrix}G_I;\eta_I^X;([2]_0;\mu;\mathrm{Id})_1\\C\triangleleft([100]_0^X;\mu;\mathrm{Id})_M
\end{matrix}\right\rangle;\mu_{I,C};R\end{align}
\end{result}
\begin{proof}[Explanation]
The evaluation cardinality of an idea is $1$ since the scoring of an idea is independent of all the other ideas. The number of criteria is $M$ as multiple criteria are used. The evaluation cardinality of a criterion is $M$ as the score or rank of each criterion used for weighting is a relative measure; that is, relative to all the other criteria. As such, the CHNRI method is $1/M/M$-evaluable, with PAS structure $\left\langle\begin{matrix}G_I;\mathrm{AIR}_1\\C\triangleleft\mathrm{ACRE}_M\end{matrix}\right\rangle;F_{I,C};R$. The aggregate idea rating (AIR) is composed of the scoring function $S_I=[2]_0/2$ (as scores are $0$, $0.5$ or $1$), the aggregate function $A_I=\mu$ (as the mean score is computed), and the post-aggregate transform $F_I$ is the identity function. The aggregate criterion rating for evaluation (ACRE) is composed of the weight function $S_C=[100]_0$ (as an expert may assign to an idea any integer between 0 and 100 inclusive, provided the total score sums to 100 across all ideas), the aggregate(C)-function $A_C=\mu$ (as the mean score yields the weight), and the post-aggregate(C) transform $F_C$ is the identity function. For each idea, the function $F_{I,C}=\mu_{I,C}$ produces its Research Priority Score. Therefore, $\operatorname{AIR}\equiv_{\rm P_I}([2]_0;\mu;\operatorname{Id})$ using Corollary \ref{sublemma} with $\alpha=2$ and $\operatorname{ACRE}=([100]_0;\mu;\operatorname{Id})$. The G-modification $G_I\mapsto G_I;\eta_I^X$ is made (notation explained in Section \ref{mods}) as step (2) yields $G_I;\eta_I$ and the external nature of the panel provides the superscript $X$. The E-modification $[100]_0\mapsto[100]_0^X$ is made as criteria may be weighted by those not involved in the idea evaluation process.
\end{proof}
Variations to the CHNRI method include alternative criterion weighting methodology\cite{kapiriri2007setting,yoshida2016setting}, and CHNRI-Delphi composition\cite{kobeissi2021setting}. In the first variation, some CHNRI studies proposed a different weighting methodology when there were exactly $M=5$ criteria\cite{kapiriri2007setting,yoshida2016setting}. The criterion weights were calculated as follows:
    \begin{itemize}
        \item Each expert ranked each of the five criteria uniquely from 1 to 5.
        \item The weight of a criterion is $3$ divided by its mean rank across all experts.
    \end{itemize} In this case, $\operatorname{ACRE}\equiv_{\rm P_C}([5]^X;\mu;\operatorname{rc})$ where $\operatorname{rc}$ is the reciprocal function, using the $\rm P_C$ analogue of Lemma \ref{mainlemma} with $\alpha=1/3$.

\section{Discussion}\label{discussion}
In this work, a unified approach to classifying and mathematically formulating idea prioritisation methods has been proposed. The fundamental components of group decision-making (participants; ideas; criteria) were key to building the concepts of (i) the idea-criteria evaluability of a method, and (ii) its associated prioritisation attainment sequence. The prioritisation attainment sequence (PAS) is a compositional journey from idea generation to idea evaluation (an exposition of idea-criteria evaluability) to idea prioritisation, which closely follows the ideometrics framework \cite{rudan2025ideometrics}.

The examples in Section \ref{examples} demonstrate the utility of both concepts in handling large variations in scoring options, aggregation techniques and feedback-dependent mechanisms across numerous prioritisation methodologies. The PAS was designed to hold a core structure shared by all methods, with G-, E- and P-modifications allowing for more targeted variations. Capturing the idea prioritisation process within one mathematical expression may allow a more rigorous, algorithmic understanding of group decision-making for priority setting. Two specific examples of the use of the PAS (beyond notational compactness) are discussed below.

\begin{enumerate}
    \item Methodological equivalence: given two methods, PAS notation may allow for rigorous identification of the steps of idea generation, evaluation and prioritisation that are identical between the two methods. PAS notation may also identify whether differences between the two methods are due to inherently distinct rating procedures, or due to pre-/post-rating modifications (e.g. in Section \ref{examples}, the nominal group technique was shown to be methodologically identical to the Delphi ranking process when modifications were removed). Furthermore, it would be of interest to explore the use of category theory on associations between families of prioritisation attainment sequences. 
    \item Prevalence of operators: a systematic review of priority setting exercises followed by PAS computation of the method applied in each exercise could determine the most commonly used scoring functions, aggregate functions and post-aggregate transforms (cf. Table \ref{notationairtable}) for each class of idea-criteria evaluability. The association between choice of function and participant size (or idea set size) could be further investigated. 
\end{enumerate}
There are many possible extensions to (and therefore limitations of) idea-criteria evaluability and the PAS, and especially with the field of ideometrics still in its infancy, it is likely that alternative quantitative constructions of idea prioritisation may soon be developed to cover such extensions. Methodological extensions are discussed in Sections \ref{multimethod}--\ref{ideasubset}, and extensions relating to future implementation and application of the PAS are discussed in Sections \ref{rice} and \ref{automation}.

\subsection{Multi-Method Composition}\label{multimethod} In Section \ref{examples}, compositions of the form (method $W$)-(method $Y$) were mentioned as examples of methodological variations. It is important to recognise that such compositions are rarely unique even for fixed $W$, $Y$, since there are likely many ways in which certain steps in method $W$ can replace certain steps in method $Y$, which may yield a completely different set of priorities.

The concepts proposed in this paper currently do not account for a potential classification of different types of compositions. It would be of great interest and importance to develop a formal way of structuring and measuring the impact of each of $W$ and $Y$ within a $W$-$Y$ composition, and subsequently, its extension to multi-method compositions such as $W$-$Y$-$Z$. The consequences of such a formal classification may be substantial, as it may lead to the development of novel prioritisation methodologies, and perhaps, in a more meta-ideometric sense, the prioritisation of idea prioritisation methods in a given context of application.
\subsection{Inter-Criteria Interaction}\label{intercriteria}
The definition of idea-criteria evaluability includes the evaluation cardinality of a criterion which determines the structure of the aggregate criterion rating for evaluation (ACRE) in the PAS. However, the weighting methodology in the ACRE cannot currently account or adjust for the possibility that the criteria themselves may overlap with one another. The weights assigned to each criterion may be confounded by bias from over- or under-representation of certain themes due to a degree of criterion-criterion similarity. 

As an extreme case, suppose four criteria $C_1,C_2,C_3,C_4$ have respective participant-aggregated weights $w_1=40,w_2=40,w_3=15,w_4=5$. If $C_1$ and $C_2$ were inherently almost identical but phrased differently, the weights would be biased towards these criteria. If $C_1$ and $C_2$ were merged, the same weights would be $w_{1,2}\approx40,w_3=15,w_4=5$ which upon normalisation yield $w_{1,2}\approx66.7$, whereas $w_1+w_2=80$. To avoid such an extreme case, methods such as factor analysis have already been proposed\cite{wazny2019setting} in which criteria too similar are collapsed into a smaller number of criteria. However, in less extreme cases where some degree of similarity may be inevitable, factor analysis may not be sufficient.

One potential solution addressing the quantification of overlap is through group decision-making. Participants may be asked to evaluate the degree of overlap for each distinct pair of criteria $(C_j,C_{j'})$ using a preset overlap-scoring function, where the definition of overlap must be clearly defined beforehand. The transformed aggregate overlap scores may then be combined with the usual criterion weights, so that the idea-criteria evaluability may be expressed as $1/M/(M\times2)$ in the case of CHNRI-overlap extension, since overlap would be evaluated pairwise. The feasibility and degree of impact of this approach remain to be tested; a starting point would be to translate existing inter-criteria interaction methodologies\cite{grabisch2016fuzzy,grabisch2000application} from fuzzy measure theory to the language the proposed framework provides.
\subsection{Idea Subset Evaluation}\label{ideasubset} The PAS does not yet account for the situation where not all ideas are evaluated by every participant. This may occur by design when the set of ideas for evaluation becomes large (so it may not be feasible for a participant to score every idea, especially if done pairwise), or if participants are asked only to evaluate ideas within their field of expertise\cite{korte2023setting}. Methods such as triadic consensus \cite{goel2012triadic} contain an element of subset randomisation used to generate participant-specific subsets of ideas for evaluation. The PAS in its current form does not account for randomisation (which may be represented as the G-modification $G_I\mapsto G_I;\mathcal R^{N_s}$ where $\mathcal R$ is a randomisation operator and $N_s$ denotes the size of the subset), and more importantly, it is independent of the set of participants (as neither $U$ or $U_i$ appear in the PAS). It would be useful to develop notation denoting systemic partial aggregation of scores due to participant non-involvement in the evaluation of certain ideas.

\subsection{Randomised Ideometrics-Controlled Experiments}\label{rice} The theory of randomised controlled trials has recently been applied in the area of Delphi study designs\cite{del2023rating,quirke2023multi}. In a more general spirit, the concepts of idea-criteria evaluability and PAS may contribute to a rigorous approach of designing randomised ideometrics-controlled experiments (RICE). For the former concept, a potential example is to determine an acceptable range of participant sample sizes\cite{manyara2024sample} for different classes of idea-criteria evaluability, where acceptability may be defined through stabilisation of priorities, or convergence of internal consistency of ranks across participants (perhaps based on the central limit theorem). For the latter concept, a potential example is to determine the integer $V$ such that the order of prioritised ideas generated from the PAS $\left\langle\begin{matrix}I\triangleleft([V];\mu;\operatorname{Id})_1\\\mathrm{Id}
\end{matrix}\right\rangle;\operatorname{Id};R$ is as similar as that generated from the PAS $\left\langle\begin{matrix}I\triangleleft(1;\mu;\operatorname{Id};\mu;\operatorname{Id})_2\\\mathrm{Id}
\end{matrix}\right\rangle;\operatorname{Id};R$. Extensions of the PAS for RICE analysis may involve formulating imputation strategies or subgroup analyses of priorities.

\subsection{Priority-Setting Automation}\label{automation}
The PAS structure may be used to train artificial intelligence models to compute the PAS for a much larger collection of methods than discussed in this paper, which can in turn lead to the automated development of novel idea prioritisation methodologies. The models could then run simulation studies to determine the robustness of such methodologies and the sensitivity of each of their modified components relative to the lists of priorities obtained. However, the areas of artificial intelligence-assisted decision-making and how PAS-learning may assist with improved automation and accuracy of priority setting warrant a separate discussion and are beyond the scope of this paper.

\section{Conclusions}

A framework has been developed that mathematically describes the idea generation, evaluation and prioritisation stages of ideometrics. The framework rests on two concepts. Firstly, idea-criteria evaluability provides a broad methodological classification based on idea evaluation characteristics. Secondly, the prioritisation attainment sequence is method-specific, and expands on idea-criteria evaluability by recording the core mathematical operations involved in idea generation, evaluation and prioritisation, and collating them into one formula through reverse functional composition.

The prioritisation attainment sequence may provide a foundation to formally analyse properties unique to a  method or shared between methods, and aid the design of future ideometrics studies, with the ultimate goal being to ensure the ideas prioritised using a given methodology are truly the priorities to implement.

\section*{Acknowledgements}
WPL thanks Igor Rudan and Nicholas Dolan for stimulating conversations about ideometrics that helped motivate this work.

\section*{Funding}
No funding was received for this work.

\section*{Authorship contributions}
WPL conceived of this work, developed its methodology, conducted the formal analysis and wrote the manuscript. WPL is the guarantor. WPL declares the use of GPT-5 in the searching of literature, and the understanding of literature through summaries and explanations. After using this tool, WPL reviewed and edited the manuscript as needed, and takes full responsibility for its content. No artificial intelligence tool or large language model was used for the conception, design, analysis or writing of this work.

\section*{Disclosure of interest}
WPL completed the ICMJE uniform disclosure form at \url{www.icmje.org/disclosure-of-interest/} and discloses the following activities and/or relationships: funding to travel to and present this work at the 7th ISoGH (International Society of Global Health) Conference on Global Health. 
\bibliographystyle{vancouver}   
\bibliography{References}
\end{document}